# Anion-displacement Polar Order in Incommensurate Antiferroelectrics for Ultra-high Efficiency Capacitive Storage

Yongbo Fan[1,2,3§], Chao Xu[1§], Zhihong Luo[4§], Chaoliang Zhang[5], Xiyang Wang[1], Lu Li[1], Jingyang Xu[6], Jinbo Wang[7], Juping Xu[6,8], Molly Meng-Jung Li[1], Haijun Wu[5,*], Huiqing Fan[9], Xiangdong Ding[5], Laijun Liu[4,*], Ye Zhu[1], Shujun Zhang[10], Kui Yao[2], Haitao Huang[1,3,*]

[1] Department of Physics and Materials, The Hong Kong Polytechnic University, 11 Yuk Choi Road, Kowloon, Hong Kong, China

[2] Institute of Materials Research and Engineering, Agency for Science, Technology and Research (A*STAR), 2 Fusionopolis Way, 138634, Singapore

[3] Shenzhen Research Institute, The Hong Kong Polytechnic University, Guangdong, Shenzhen 518057, China

[4] Guangxi Key Lab of Optical and Electronic Functional Materials and Devices; Key Laboratory of New Processing Technology for Nonferrous Metal & Materials, Ministry of Education of China; College of Materials Science and Engineering; Guilin University of Technology, Guilin, 541004, China

[5] State Key Laboratory for Mechanical Behavior of Materials, Xi'an Jiaotong University, Xi'an 710049, China

[6] Institute of High Energy Physics, Chinese Academy of Sciences, Beijing 100049, China

[7] Guangdong Qili New Materials Technology Co., Ltd., Dongguan 523412, China

[8] China Spallation Neutron Source Science Center, Dongguan 523803, China

[9] State Key Laboratory of Solidification Processing, School of Materials Science and Engineering, Northwestern Polytechnical University, Xi'an 710072, China

[10] Department of Chemistry, City University of Hong Kong, Kowloon, Hong Kong, China

* Corresponding authors: wuhaijunnavy@xjtu.edu.cn (H.W.), ljliu2@163.com (L.L), aphhuang@polyu.edu.hk (H.H.)

[§] Y.F., C.X. and Z.L. contributed equally to this work

# Abstract

Dielectric energy storage capacitors are crucial components in modern electrical and electronic systems. Simultaneously achieving high recoverable energy storage density ($W_{rec}$) and efficiency ($\eta$) remains challenging due to domain-switching and charge-transport losses. Here, we address this via a multilevel structural co-optimization strategy, establishing projected nanocolumn-like domains within an antiferroelectric host matrix. The resulting field-sensitive incommensurate ferroic order reduces the pulsed discharge time ($t_{0.9}$ = 26 ns), enabling ultrafast discharge kinetics. Concurrently, sub-atomic engineering of local cation–anion environments enhance local dipole moments to sustain high polarization. Consequently, this synergistic electronic, atomic, and microstructural modulation delivers exceptional energy storage performance, featuring an $\eta$ of 97.1% at 1600 kV $cm^{-1}$ and a $W_{rec}$ >28J $cm^{-3}$ in a prototype multilayer ceramic capacitor (MLCC). This quantified (sub)atomic electron–ion distribution provides a fresh perspective for understanding high-performance electronic systems and outlines a clear path for next-generation energy storage materials.

# Introduction

The rapid advancement of renewable energy technologies and the global shift toward electrification are driving an unprecedented demand for diversified energy storage solutions[1-3]. While electrochemical systems, such as lithium-ion batteries and supercapacitors, excel in high-capacity, long-term energy storage, their sluggish charge-discharge kinetics - governed by mass transport and electrochemical reactions - render them incapable of managing microsecond-to-nanosecond high-power pulses[4, 5]. In contrast, dielectric capacitors operate via rapid electrostatic and physical polarization timescales, yielding power densities orders of magnitude higher than those of their electrochemical counterparts[6-8]. This unique capability makes them indispensable for power conditioning, alternating current (AC) filtering, and transient surge protection in grid-scale electronics, unmanned aerial vehicles, and electric vehicles (EVs)[9-11]. Within the EV sector alone, the deployment of multilayer ceramic capacitors (MLCCs) is projected to quadruple over the next decade from the current average of ~100,000 units per vehicle. However, the relatively low energy storage density of conventional dielectrics compared to batteries imposes a severe volume penalty on power modules. Significantly enhancing both the recoverable energy storage density ($W_{rec}$) and efficiency ($\eta$) beyond the limits of state-of-the-art of $BaTiO_3$-based commercial MLCCs would dramatically miniaturize onboard power electronics, directly accelerating the transition to sustainable electrification. Consequently, the rational design of high-performance bulk dielectric materials has become critical research imperative[5, 12-14].

Manipulating ferroic superstructures has emerged as a powerful strategy to unlock exceptional functional properties, including piezoelectric, capacitive, and magnetoelectric responses[15-18]. However, prevailing approaches for high-performance dielectrics frequently rely on thin-film architectures deposited via complex, cost-intensive vacuum techniques[19-21]. While thin films exhibit impressive normalized metrics (e.g., energy density per unit thickness of the active layer), their reliance on inactive substrates inherently penalizes the gravimetric and volumetric efficiency of the overall device[22, 23]. Furthermore, polymer-based dielectrics suffer from structural degradation in high-temperature environments. By comparison, bulk ceramic processing via conventional powder metallurgy offers a highly scalable, cost-effective, and industrially compatible pathway. This makes bulk ceramics uniquely suited for immediate high-power deployment, such as in the power electronic inverters of EVs and the pulse-power modules of cardiac pacemakers[24].

To date, a wide spectrum of perovskite systems - including $BaTiO_3$ (BT), $PbZrO_3$ (PZ), $(Na_{0.5}Bi_{0.5})TiO_3$, $(K_{0.5}Na_{0.5})NbO_3$, $BiFeO_3$ (BF), $Bi(Mg_{0.5}Ti_{0.5})O_3$ (BMT), $Pb(Zr,Ti)O_3$ (PZT) based solid solutions - have been extensively explored for dielectric energy storage[11, 25-30]. Among them, $NaNbO_3$ (NN) stands out, attracting significant interest because of the coexistence and competition of multiple ferroelectric/antiferroelectric ground states and complex phase transitions, which originate from its unique superlattice structure[17, 31-34]. This structure, characterized by coupled oxygen displacements, offers substantial scope for structural tuning and performance enhancement[35, 36]. Although field-induced FE-AFE phase transitions in NN offer immense potential for substantial polarizability changes[37-40], and recent evidence underscores that its bulk ferroelectricity is fundamentally governed by anion displacements[41], leveraging this unique feature for high-density energy storage remains an elusive challenge. This difficulty stems primarily from the inherent complexity and thermal sensitivity of these competing phases[42-44]. While the exceptional resilience of the NN superstructure to heavy chemical doping highlights its promise for next-generation commercial dielectrics[13, 45-47], a comprehensive, multiscale understanding of how these local structural anomalies dictate macroscopic performance is still missing. This gap in knowledge prompts a fundamental question: is there a universal governing principle that can decouple the trade-off between polarization and breakdown strength in complex perovskites?

To address this issue, we propose a prospective, hierarchical co-optimization strategy. Using $NaNbO_3$ (NN) as the base matrix, we first introduce 10 mol% of an equimolar end-member, $(Ba_{1/3}Ca_{1/3}Sr_{1/3})(Zr_{1/2}Ti_{1/2})O_3$. The equimolar ratio maximizes configurational entropy, disrupting long-range ferroelectric order into a highly reversible relaxor (RFE) state that delivers high $\eta$, albeit with a slight reduction in maximum polarization ($P_{\max}$)[47]. To recover $P_{\max}$ without sacrificing the fast-switching kinetics, we co-dope $La(Mg_{2/3}Nb_{1/3})O_3$ (LMN) as a functional modifier. Here, highly polarizable A-site $La^{3+}$ ions compensate for polarization loss, while heterovalent B-site $(Mg_{2/3}Nb_{1/3})$ pairs induce local charge disorder and chemical fluctuations, providing low-barrier nucleation sites for ultra-fast dipole flipping and the potential of slim polarization hysteresis loop corresponding to high efficiency.

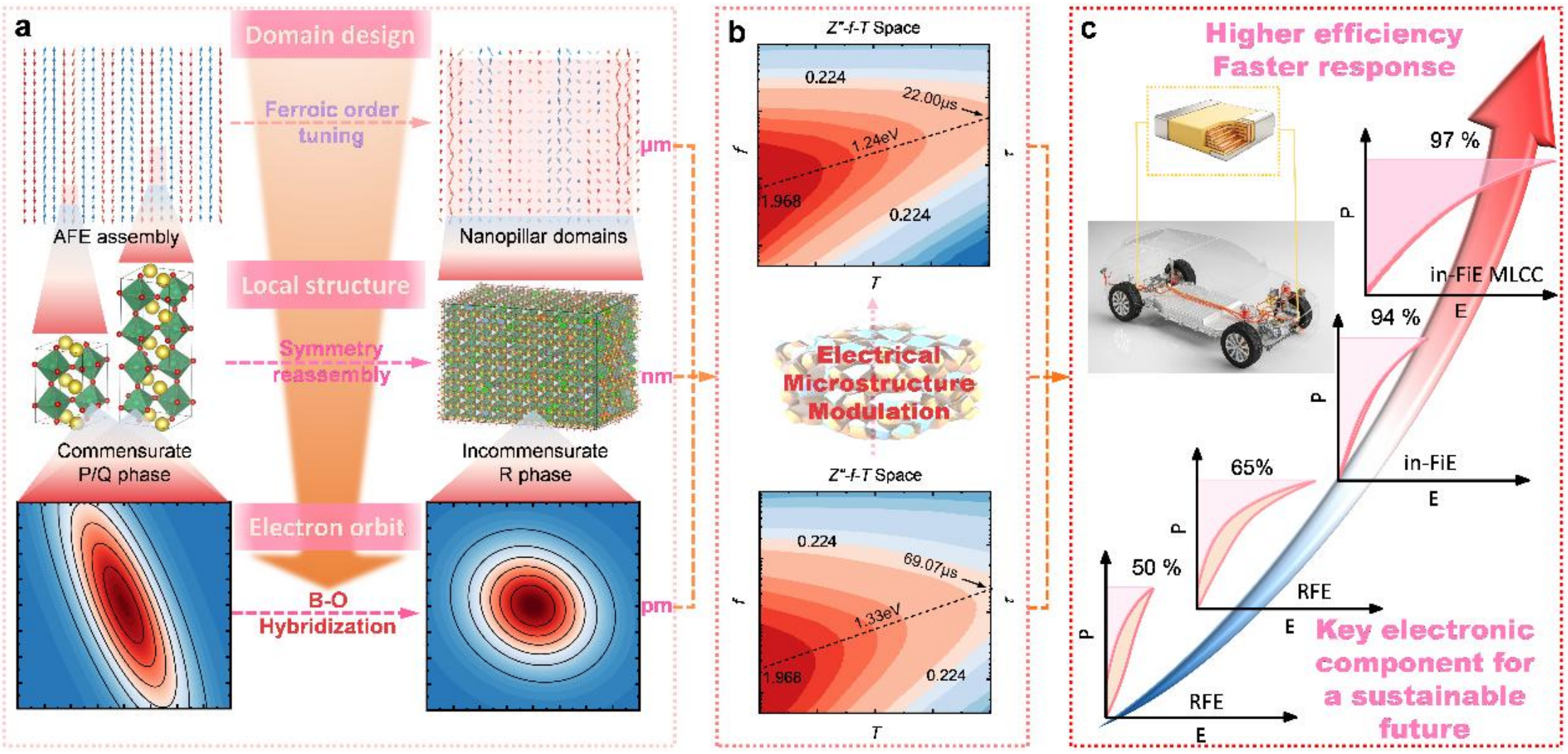

**Figure 1.** Ferroic-electronic co-optimization mechanism for high-field, high-efficiency dielectric energy storage. (a) Schematic illustrating the multiscale co-optimization strategy spanning ferroelectric domains, local symmetry, and electronic orbit states. (b) Electrical microstructure optimization with enhanced resistivity and shortened impedance relaxation times. (c) Enhanced energy storage performance of the 100$x$LMN, enabling high-power capacitive discharge in demanding energy applications. (The schematic artwork in c was generated using Gemini 3 and edited by the authors.)

Guided by this design hypothesis, we synthesize a model ceramic system: ($(0.9-x)NaNbO_3$-$0.1(Ba_{1/3}Ca_{1/3}Sr_{1/3})(Zr_{1/2}Ti_{1/2})O_3$-$xLa(Mg_{2/3}Nb_{1/3})O_3$, 100$x$LMN). Utilizing a comprehensive suite of advanced characterization techniques, including HAADF-STEM, synchrotron X-ray pair distribution function (PDF), X-ray absorption spectroscopy (XAS), and neutron total scattering PDF, we systematically resolve the domain configurations, local ferroic order, and electronic states from the atomic to the macroscopic scale. This multi-modal and multi-scale analysis explicitly elucidates the physical mechanisms underpinning the synergistic performance enhancement in our pseudo-antiferroelectric niobate system (Figure 1a)[48]. Crucially, this structural modulation results in a two-fold reduction in dielectric relaxation time and a concurrent increase in electrical resistivity, significantly boosting the material's reliability and insulation strength (Figure 1b). Ultimately, the achieved combination of an ultrahigh breakdown strength ($E_b$), record-high recoverable energy density ($W_{rec}$), and near-unity efficiency ($\eta$) establishes this class of lead-free ceramics as a prime candidate for next-generation power electronics in sustainable energy systems (Figure 1c).

# Results

## Energy storage performance

The capacitive energy storage performance of 100$x$LMN is evaluated by high-field polarization-electric field (P-E) hysteresis loop measurements (Figure 2 and Supplementary Figure 1, 2). As $x$ increases, both the maximum polarization ($P_{max}$) and breakdown strength ($E_b$) initially rise, peaking at 4LMN, before declining to 8LMN, which exhibits a response characteristic of a linear dielectric (Figure 2a). The superior $E_b$ and reliability of 4LMN are further corroborated by statistical Weibull distribution analysis[49], revealing a high characteristic breakdown strength and a remarkably large shape parameter ($\beta$) of 55 (Figure 2b), indicative of excellent dielectric homogeneity and reliability. The 95% confidence bands and associated parameter uncertainties are included in the Weibull distribution plot to provide a rigorous statistical estimate of the breakdown strength and Weibull modulus.

To elucidate the physical mechanisms underlying this enhanced breakdown strength, we systematically investigated the high-field leakage current behavior (Supplementary Figure 3). Quantitative conduction modeling reveals a competitive interplay between interface-controlled Schottky emission (governed by the interfacial Schottky barrier height) and bulk-limited Poole-Frenkel (P-F) emission (dictated by the thermal excitation of carriers from bulk trap states) at elevated electric fields. Notably, the multi-element chemical tuning in 4LMN effectively suppresses both interfacial charge injection and bulk carrier hopping conduction. This concurrent mitigation of electronic transport across multiple length scales directly explains the significantly reduced high-field leakage current and the delayed onset of electrical breakdown.

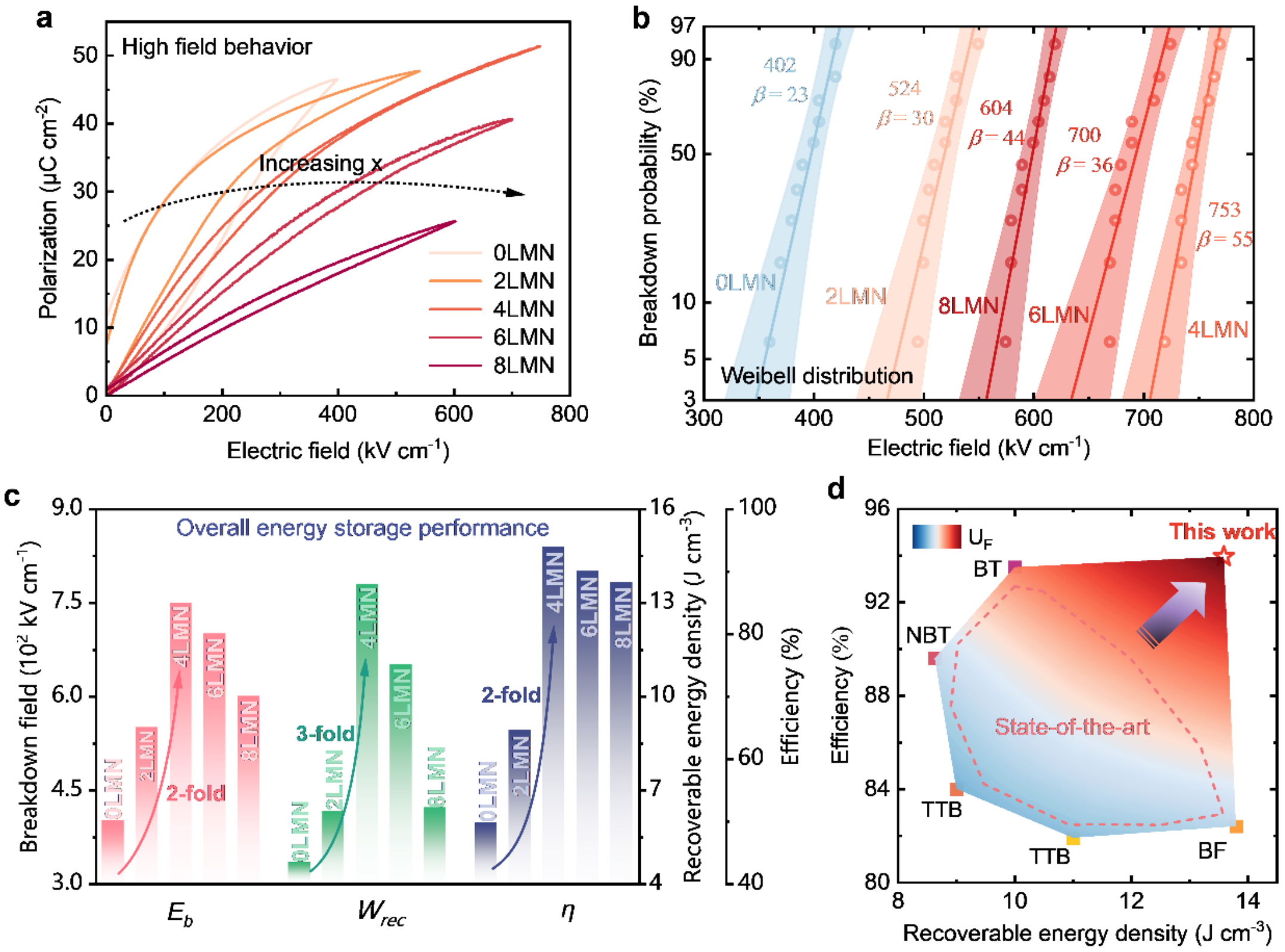

**Figure 2.** Energy storage performance of 100$x$LMN ceramics. (a) P-E hysteresis loops measured slightly below the respective breakdown strength ($E_b$) for different $x$ compositions. (b) Weibull distribution analyses of $E_b$ for 100$x$LMN ceramics, highlighting the high reliability of 4LMN ($\beta = 55$). (c) Compositional evolution of key energy storage parameters: $E_b$, recoverable energy density ($W_{rec}$), and efficiency ($\eta$). (d) Comparison of $W_{rec}$, $\eta$ and figure-of-merit ($U_F$) for 4LMN against current state-of-the-art bulk dielectric energy storage materials.

The evolution of key energy storage parameters with increasing $x$ confirms the trends observed in the P-E loops and identifies the optimal composition around 4LMN (Figure 2c). Critically, the incorporation of LMN enhances the $E_b$ substantially, from 400 kV $cm^{-1}$ to 750 kV $cm^{-1}$ with LMN addition. Furthermore, the $W_{rec}$ and $\eta$ are significantly boosted, achieving enhancements of approximately 200% and 100%, respectively, compared to the base composition. Remarkably, 4LMN demonstrates superior performance in critical metrics ($W_{rec}$, $\eta$, and figure-of-merit $U_F$ (=$W_{rec}/(1-\eta)$) when benchmarked against state-of-the-art bulk dielectric energy storage materials (Figure 2d). Physically, $U_F$ integrates both energy density and efficiency into a single quantitative index, avoiding the bias of evaluating either metric in isolation for dielectric energy storage materials. The success of our multilevel structural co-optimization strategy is unequivocally demonstrated by the simultaneous achievement of an ultrahigh $W_{rec}$ of 13.59 J $cm^{-3}$ and a record-high $\eta$ of 93.95% is achieved simultaneously in 4LMN (Figure 2d).

## Ferroic order optimization

The structural distortion in perovskite oxides is directly reflected by the Goldschmidt tolerance factor ($t$). Calculations of $t$ for 100$x$LMN (method provided in the Supporting Information) yield values ranging from 0.966 to 0.969 (Supplementary Figure 4a), indicative of a perovskite structure stabilized by oxygen octahedral rotations. Raman spectroscopy further provides insights into the local structural evolution (Supplementary Figure 5a). The gradual broadening of the vibration modes around ~200 $cm^{-1}$ (A-site translational modes) and ~600 $cm^{-1}$ ($BO_6$ octahedral bending/stretching modes) with increasing $x$ signifies a decrease in local structural symmetry and enhanced lattice disruption. Furthermore, the enhanced intensity of the high-frequency mode around ~870 $cm^{-1}$ highlights the intensification of local structural disorder induced by LMN incorporation. Rietveld refinement of X-ray diffraction (XRD) data confirms the presence of the oxygen octahedral rotations and reveals a long-range ordered pattern, resulting in a superlattice structure within an orthorhombic symmetry framework (Supplementary Figure 5b, 6). However, as XRD provides an averaged picture of long-range order, it offers limited insight into local symmetry deviations or sub-ionic scale distortions. To probe these critical aspects, we employed advanced synchrotron and neutron scattering techniques in next session of this work. Additionally, configurational entropy - an important descriptor of structural features, increases from low to medium levels with LMN addition (Supplementary Figure 4b), consistent with the increase in $x$. Scanning electron microscopy (SEM) reveals a reduction in grain size upon LMN incorporation, alongside homogeneous elemental distribution confirmed by energy-dispersive X-ray spectroscopy (EDX) mapping (Supplementary Figure 7, 8). These microstructure features are favorable for an enhanced $E_b$ demonstrated in the material performance[42]. Macroscopic dielectric characterization shows the disappearance of permittivity peaks and a reduced gradient in permittivity-temperature curves with increasing $x$, suggesting a suppression of long-range ferroelectric phase transition temperatures (Supplementary Figure 9). While these techniques collectively signal changes in ferroic behavior, they lack the spatial resolution to elucidate the atomic-scale origins of the exceptional energy storage performance. We therefore turned to high-resolution electron microscopy and high energy synchrotron spectroscopy.

Our advanced characterization reveals a unique atomic level ferroic order transition in 100$x$LMN that underpins its outstanding performance. Analysis of Fast Fourier Transform (FFT) patterns and Selected Area Electron Diffraction (SAED) across multiple zone axes (Supplementary Figure 10) indicates a structural evolution with increasing $x$: from a commensurate antiferroelectric P phase ($Pbma$ space group, No. 57, equivalent to $Pbcm$) to an incommensurate ferrielectric R phase featuring a local $Pnmm$ space group symmetry (Figure 3a, b)[43]. Our base material 0LMN is in the same symmetry as the canonical antiferroelectric $PbZrO_3$[50], providing an ideal platform for the large $W_{rec}$. Both phases retain orthorhombic symmetry with superlattice reflections but exhibit subtle differences in their oxygen octahedral tilting modes. To directly visualize the atomic-scale polarization, we performed atomic-resolution High-Angle Annular Dark-Field Scanning Transmission Electron Microscopy (HAADF-STEM) imaging along the pseudocubic $[001]_c$ zone axis (Figure 3c). Atomic displacement mapping derived from these images explicitly delineates the ferroic order, revealing a distinct transformation: the commensurate antiferroelectric (AFE) ordering (characterized by a fourfold superlattice periodicity) in 0LMN evolves into an incommensurate ferrielectric (in-FiE) ordering (exhibiting a complex, low-symmetry superlattice) in 4LMN (Figure 3d, e). Crucially, the incommensurate modulation in 4LMN is confirmed by the satellite reflections in SAED, yielding a non-integer modulation wavevector of $q \approx 0.157\, \mathrm{a}_c^*$ and an average modulation wavelength of $\lambda \approx 6.37a_c$ (Supplementary Figure 11). On the atomic scale, the term “in-FiE” refers to a spatially modulated structural state characterized by asymmetric neighboring antiparallel dipole displacements whose modulation period is incommensurate with the primary lattice. Locally, the polarization displacement maps (Figure 3e) reveal spatial fluctuations in nanodomain widths, reflecting local aperiodicity of the incommensurate modulation.

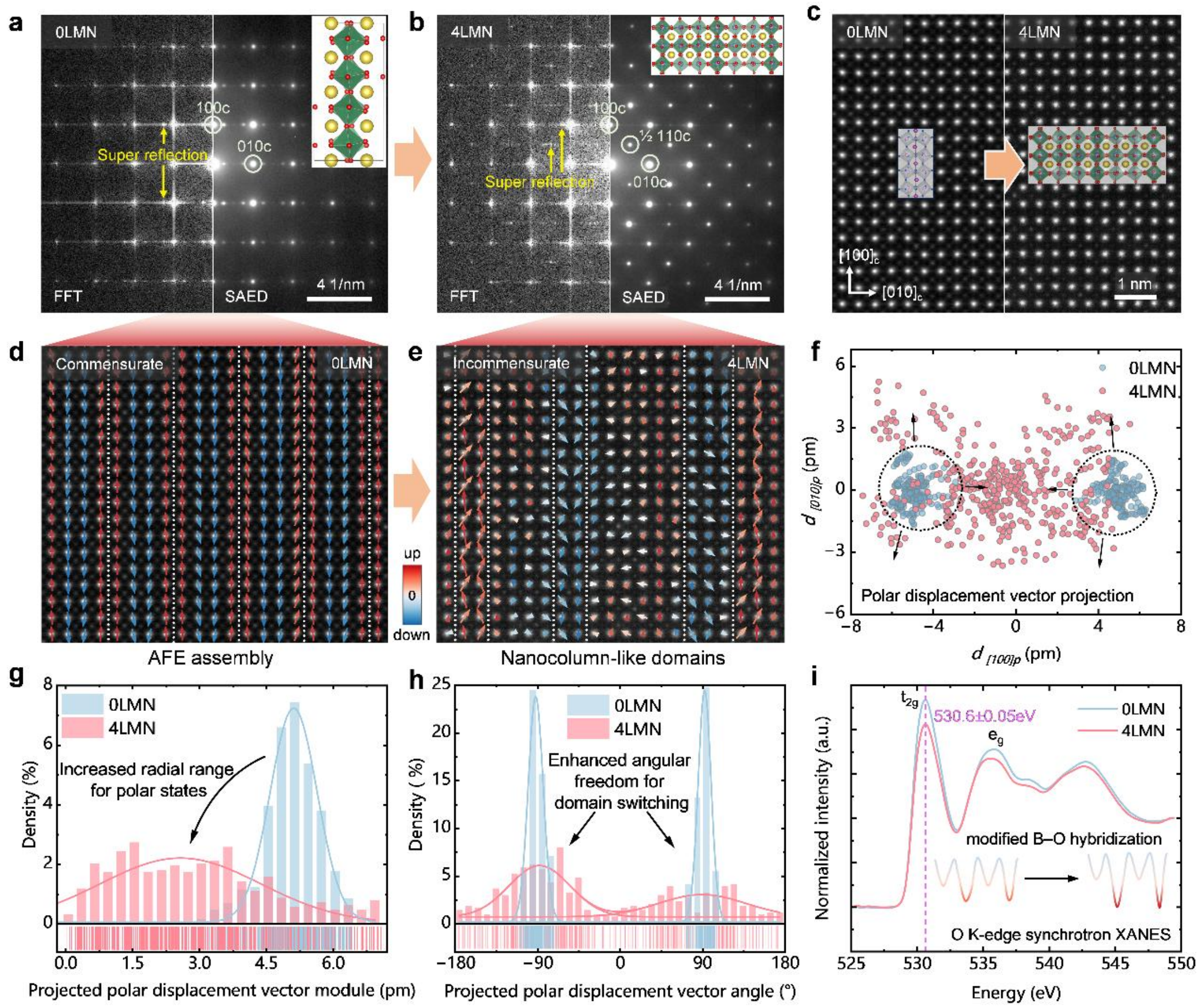

**Figure 3.** Evolution of ferroic order and domain structure in 100$x$LMN ceramics. (a) Fast Fourier Transform (FFT) pattern and corresponding Selected Area Electron Diffraction (SAED) pattern of 0LMN (pseudocubic $[001]_c$ zone axis), highlighting superlattice reflections (arrows). Inset: Schematic unit cell model of the P phase superstructure. (b) FFT and SAED pattern of 6LMN (pseudocubic $[001]_c$ zone axis),

highlighting superlattice reflections (arrows). Inset: Schematic unit cell model of the R phase superstructure. (c) Atomic-resolution HAADF-STEM images of 0LMN (left) and 4LMN (right) viewed along $[001]_c$ zone axis. (d) Atomic displacement vector map derived from (c) for 0LMN, revealing commensurate antiferroelectric order, relative vector directions indicated by colors. (e) Atomic displacement vector map for 4LMN, revealing incommensurate ferrielectric (in-FiE) ordering with projected nanocolumn-like domain structure, relative vector directions indicated by colors. (f) Statistical distribution of polar displacement vector endpoints projected onto the pseudocubic $[010]_c$-$[100]_c$ plane for 0LMN (blue) and 4LMN (pink). Vector origin is fixed. (g) Gaussian-fitted histograms of polar displacement vector magnitudes for 0LMN and 4LMN. (h) Gaussian-fitted histograms of displacement polar vector angles relative to the pseudocubic $[010]_c$ direction (0°) for 0LMN and 4LMN. (i) O K-edge XANES spectra for 0LMN and 4LMN. Inset: Schematic illustration of the modified B-O hybridization character inferred from the reduced edge jump intensity.

This transition is quantitatively corroborated by statistical analysis of atomic displacements and polar displacement vector distributions (Supplementary Figure 12 and Figure 3f-h). Key findings include: 1. Atomic Displacement Spread: For displacements along the pseudocubic $[100]_c$ direction, the distinct bimodal distribution (characteristic of antiparallel AFE order) in 0LMN broadens significantly in 4LMN (Supplementary Figure 12a, b). Similarly, displacements along pseudocubic $[010]_c$ exhibit a much wider distribution span in 4LMN compared to 0LMN (Supplementary Figure 12c, d). 2. The in-FiE type of structural feature together with the electrical characteristics of $x$LMN position our material as one of the newest discovered non-collinear pseudo-antiferroelectric materials[48]. 3. More importantly, the dramatic change in atomic displacement mode led to a crucial polar order transition: The polar displacement vectors in 4LMN show a broader radial distribution (indicating a wider range of polarization magnitudes) and a more isotropic angular distribution (signifying reduced orientational preference) compared to the more confined distribution in 0LMN (Figure 3f-h). Recent study suggests that the physical essence of such a shift in ferroelectric material could be the chemical fluctuation driven by B site incorporation of $Mg^{2+}$ in niobate, which caused a large negative enthalpy effect during the synthesis of 4LMN. This marks our work to be the first demonstration of the functionalization of this effect[51].

Significantly, high-energy synchrotron X-ray absorption spectroscopy offers critical insights into the bonding state evolution in functional oxides and its correlation with dielectric performance. X-ray Absorption Near-Edge Structure (XANES) spectroscopy at the O K-edge shows an unchanged absorption edge position at 530.6 eV across all compositions (Figure 3i and Supplementary Figure 13), indicating a preserved local oxygen coordination number. Critically, a reduction in edge jump density is observed upon composition tuning. These spectral intensity modifications are consistent with a modified B-O hybridization and bonding character[52]. Furthermore, the intensity ratio of $I(t_{2g})/I(e_g)$ in the O K-edge spectra decreases with doping, reflecting a reduction in the average valence of the B-site cations[53]. These electronic structure modifications provide the fundamental basis for the material’s high dielectric performance, although further theoretical investigations will be valuable to quantitatively solidify this link. It should be noted that local polarization maps derived from HAADF-STEM images rely on the B-site cation displacement relative to the surrounding A-site center ($\delta_{\text{B-A_center}}$). In displacive perovskite ferroelectrics, this relative displacement serves as a quantitative proxy for local polarization magnitude and direction via the Abrahams linear relation ($P_s = \kappa \cdot \delta Z$)[54], as detailed in Supplementary Information. While complementary bulk sensitivity to oxygen displacements is provided by neutron PDF analysis, direct real-space visualization of the light oxygen sublattice using ABF- or iDPC-STEM will be pursued in future studies to further examine the local cation - anion dipoles.

Beyond the macroscopically averaged ferroic characteristics, atomic-resolution imaging uncovers a high density of domain boundaries within the 4LMN matrix (Figure 4). The local polarization displacement vectors flanking these boundaries adopt a well-defined antiparallel configuration (Figure 4b, c), thereby embedding a substantial interfacial energy within the distorted lattice. While such antiparallel configurations effectively minimize depolarizing electrostatic energy, the ultrahigh density of these nanoscale boundaries within the heavily distorted incommensurate lattice accommodates localized polarization gradient ($\nabla P$) and increased elastic strain energies. This structural configuration may facilitate field-induced polarization reconfiguration by providing accessible nucleation sites, thereby offering a plausible structural rationale for the enhanced $W_{rec}$ in 4LMN, although future operando or field-dependent characterizations will be valuable to quantitatively measure the dynamic switching barriers.

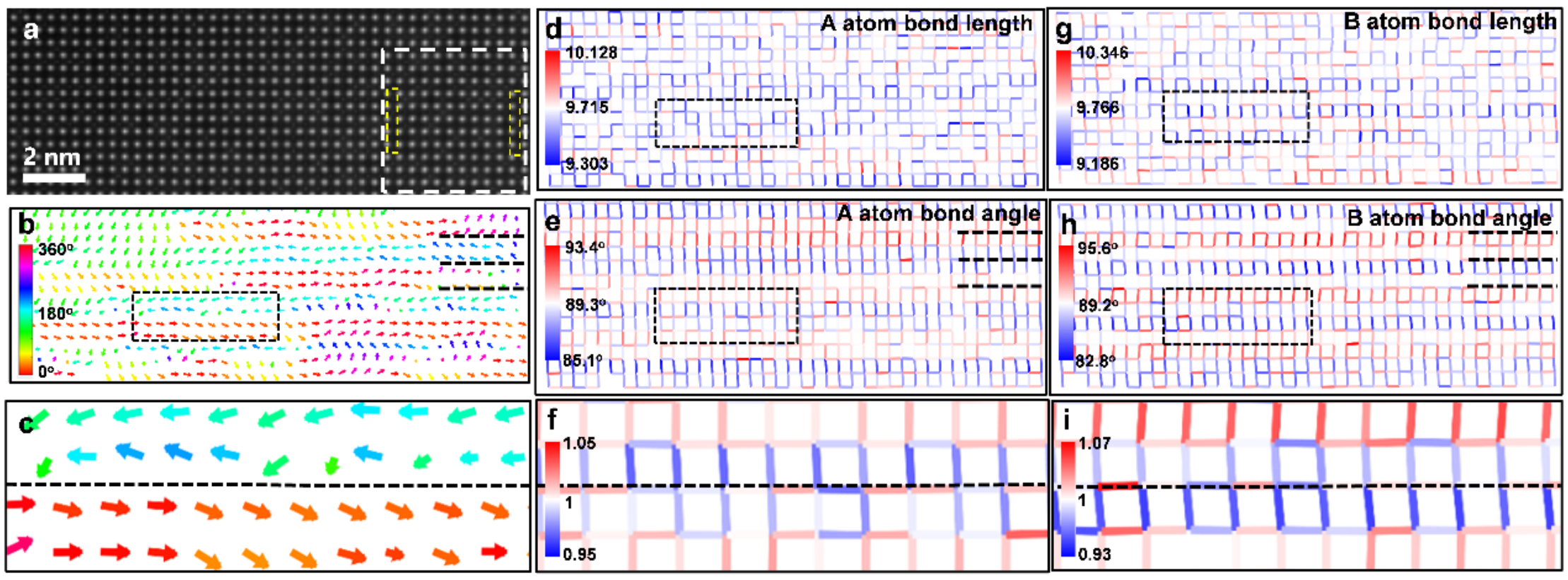

**Figure 4.** Atomic structure, local polarization, and bonding distortions near a domain boundary in 4LMN. (a) Atomic-resolution HAADF-STEM image; the inset is the corresponding FFT pattern. (b) Local polarization displacement vector mapping derived from atomic-column displacements. The black dashed line denotes the domain boundary, and the rectangular boxes indicate the regions selected for local structural analysis. (c) Magnified polarization displacement vector map near the domain boundary, illustrating the spatial variation in polarization orientation across the interface. Spatial distribution of (d) bond lengths and (e) bond angles associated with the A-site atoms. (f) Magnified view of the local A-site coordination structure within the selected region, revealing bond angle variations across the domain boundary. Spatial distributions of (g) bond lengths and (h) bond angles associated with the B-site atoms. (i) Magnified view of the local B-site coordination geometry, revealing pronounced local bonding distortions near the boundary. For panels (d)-(i), red and blue colors signify positive and negative deviations from the reference or average values, respectively.

Intriguingly, quantitative sub-atomic analysis reveals that while the local bond lengths surrounding both A- and B-site cations fluctuate stochastically across the domain/phase boundaries, the corresponding bond angles exhibit a highly coordinated, systematic modulation upon approaching the interfaces (Figure 4d-i). This divergence implies a highly symmetric profile for both electrostatic and elastic energy across the boundary, strongly demonstrating that these interfaces preserve inversion symmetry. Such inversion-symmetric boundaries represent a definitive signature of antiferroelectric (AFE) order, which is successfully stabilized here within a relaxed framework. The realization of this unique, non-collinear in-FiE microstructure offers a fresh conceptual paradigm for breaking the performance trade-offs in lead-free dielectrics.

## Local atomic polar configurations

Building upon the observed unique in-FiE domain assembly in 4LMN by electron microscopy and its link to ultrahigh energy storage performance, we leverage recent transformative advances in high-energy synchrotron and neutron scattering facilities and techniques[55-57]. These bulk-penetrating, spectroscopic methods provide information depth that surpasses the inherent spatial and analytical limits of electron microscopy[14, 58, 59], granting unprecedented access to the true polar state and electron-density deformation at the sub-atomic scale. In this section, we employ quantitative computational modeling based on synchrotron X-ray and neutron total scattering data to decode the atomic-scale origins of polarization.

Specifically, through pair distribution function (PDF) analysis and Reverse Monte Carlo (RMC) simulation, we elucidate the distinct contributions of A-site and B-site cations to the overall polarization at the Ångström level. Prompted by recent discovery of anion-displacement-dominated ferroelectricity in free standing thin films[41], we quantitatively evaluate, for the first time in a bulk material, the role of O-site displacements. Our analysis reveals significant anion displacements that are intricately linked to the polar order, providing a new dimension for understanding displacive ferroelectricity and designing related functional materials. Furthermore, leveraging the refined structural model, we propose and validate two universal descriptors for $BO_6$ octahedral distortions applicable across oxides with $BO_6$ octahedra, such as perovskites and layered perovskite materials. These insights provide a foundation for rational design of next-generation energy storage materials, catalysts and ferroelectric materials which involve the coupling of $BO_6$ octahedral tilting with other order parameters contributing to the overall performance of the material[60-63].

Commencing with synchrotron total scattering experiments on the optimized 4LMN and reference 0LMN samples, we derived the reciprocal space structure factor $S(Q)$ and the real-space pair distribution function $G(r)$ (Figure 5a and Supplementary Figure 14, 15). The $G(r)$ profile is particularly crucial as it encodes direct, distance-resolved information about all atom pairs (chemical bonds), especially prominent for nearest neighbors (Figure 5b). The high penetration depth and spatial resolution of synchrotron X-rays enable precise quantification of atomic positions within bulk materials (Supplementary Figure 16). Compared to 0LMN, the $G(r)$ profile of the energy-storage-optimized 4LMN exhibits distinct changes in peak intensities corresponding to the B-O, A-B, A-A, and B-B atomic pairs within r < 5 Å (Figure 5a). This variation in $G(r)$ amplitude primarily arises from the modification of the coherent neutron scattering lengths due to the chemical incorporation of LMN into the host matrix. More importantly, despite this complex multi-element substitution, the local structural peaks do not exhibit significant broadening relative to the pristine 0LMN. The preservation of these well-defined pair-distance distributions indicates that the LMN substitution does not introduce severe local static structural disorder. Instead, the elements form an exceptional solid solution, maintaining a highly homogeneous and stable pseudo-perovskite framework at the local scale.

To gain deeper insights into this structural evolution, we performed real-space Rietveld refinements on the synchrotron PDF data using common structural models for NN-based systems: the ferroelectric Q phase ($P2_1ma$), the antiferroelectric P phase ($Pbma$) and antiferroelectric R phase ($Pnma$) (Supplementary Figure 17-19). For 0LMN, a range-dependent structural variation was evident: the local structure (<5 Å) aligns better with the Q phase, whereas the intermediate-range structure ($r$ = 1-20 Å) is best captured by the antiferroelectric $R$ phase and $P$ phase (Supplementary Figure 17). The discrepancy suggests the presence of local ferrielectricity/polar fluctuations within the average superstructure. In contrast, both Q and R phase models fit the 4LMN data reasonably well across local and intermediate ranges ($R_{wp}$ < 15%, variations <1%; Supplementary Figure 18), implying a highly stabilized ferrielectric state. However, the intrinsic insensitivity of synchrotron X-rays to oxygen positions - a dominant constituent governing polar distortion in this system - hindered finer structural discrimination between these highly competing phases. Therefore, to unambiguously amplify the scattering signatures of oxygen-related bonds and unveil the potential anionic polarization, neutron total scattering was further deployed.

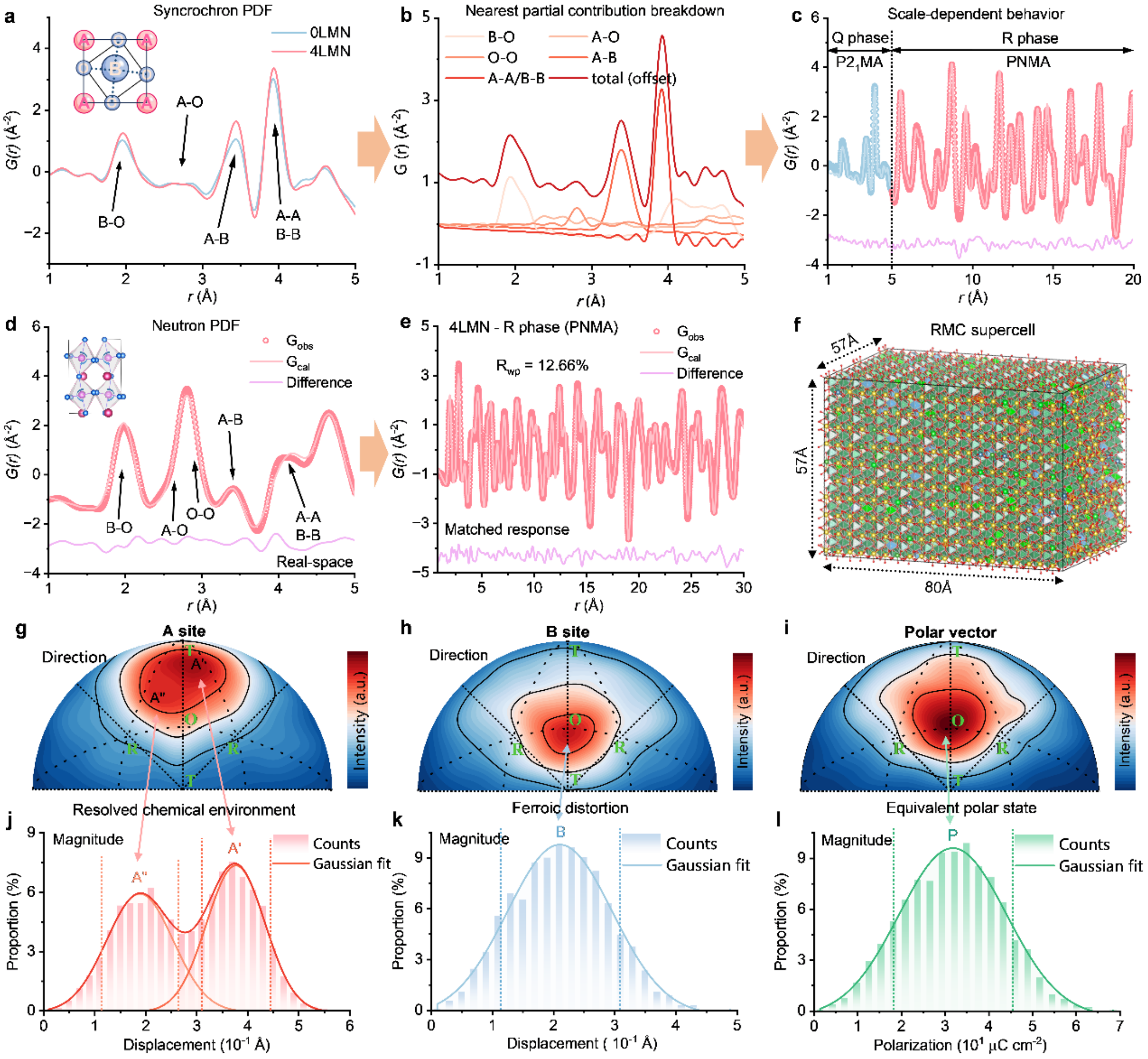

**Figure 5.** Local atomic polar structure of 100$x$LMN revealed by synchrotron/neutron PDF analysis and RMC simulation. (a) Synchrotron X-ray PDF data derived real space $G(r)$ profile of 0LMN and 4LMN with r < 5 Å. Schematic of a pristine perovskite unit

cell and approximate positions of key bond-specific response peaks are marked. (b) Partial PDF contributions for the nearest atomic pairs in $NaNbO_3$ (representative), demonstrating the bond-specific response. (c) Synchrotron X-ray PDF profiles ($G(r)$) of 0LMN over an extended range (r = 1-20 Å), highlighting range-dependent variation in structural ordering. (d) Small-box refined neutron PDF profile of 4LMN in G-r space, with a significantly enhanced response from the O related bonds. Observed (pink dot), calculated (pink line) and difference (purple line) are shown. R range: 1-5Å. (e) Full-range Rietveld refinement fit to the neutron PDF ($G(r)$) of 4LMN (r = 1-30 Å) using the incommensurate AFE R phase structural model. Observed (pink dot), calculated (pink line) and difference (purple line) are shown. (f) Superstructure model of the incommensurate AFE R phase used in the Reverse Monte Carlo (RMC) simulation of the neutron PDF data of 4LMN. (g-i) Stereographic projections (upper hemisphere) of atomic polar displacement vector with respect to the pseudocubic $[001]_c$ axis, derived from RMC modeling: (g) A-site cations, (h) B-site cations, (i) Overall polarization. Results reveal B-site-dominant polar displacements. (j-l) Corresponding histograms and fitted distribution profiles of polar displacement vector magnitudes: (j) A-site cations, (k) B-site cations, and (l) Overall polarization.

To amplify the signal from cation-oxygen bonds (A-O, B-O), we conducted neutron total scattering experiments (Figure 5d and Supplementary Figure 20). Rietveld refinement against the high-resolution neutron diffraction pattern (Bank 6, CSNS) confirms that the $R$ phase provides an excellent fit to the long-range average structure of 4LMN (Supplementary Figure 20a). Subsequent PDF analysis revealed that the ferroelectric Q phase model provided a similar fit to the neutron G(r) data for 4LMN compared to the R phase model (Figure 5e and Supplementary Figure 21, 22). This result likely stems from the in-FiE character identified earlier (last section), which is incompatible with the commensurate periodicity of the standard unit cells used in these refinements. To accurately capture this complex structure and the chemical fluctuations induced by heavy doping, we constructed a larger supercell incorporating the in-FiE feature. Using this supercell as a basis for Reverse Monte Carlo (RMC) modeling of the neutron PDF data, we successfully generated a high-fidelity “digital twin” of the 4LMN structure (Figure 5f and Supplementary Figure 23, 24).

Analysis of the RMC-derived atomic configurations yielded quantitative insights into local polarization: A-site cations exhibit two distinct chemical environments, reflected in bimodal distributions of both displacement vector directions and magnitudes, designated as A’ and A” (Figure 5g, j and Supplementary Figure 25a). B-site cations and the overall polarization vectors display unimodal, single-peak distributions in both direction and magnitude (Figure 5h, i, k, l and Supplementary Figure 25b, c). This clear dominance of B-site cation displacements in governing the net polarization unequivocally establishes their primary role in driving the dielectric energy storage functionality of NN-based systems. This methodology also provides a general approach for deconvoluting polarization origins in functional perovskites.

Critically, expanding our analysis to the O-site anions reveals a pivotal aspect of the polar distortion. The distribution of O-site displacement magnitudes relative to the cation matrix (Supplementary Figure 26a) shows a profile similar to that of the B-site, with average displacements of 0.21 Å and 0.35 Å, respectively, indicating substantial anion involvement. More strikingly, the stereographic projection of O-site displacement vectors exhibits a distinct triode-type distribution in polar direction space (Supplementary Figure 26b), a feature absent in the A- or B-site cation projections. Crucially, these O-site displacements partially counter the cation displacements; this spatial compensation modulates the net polar vector, thereby reconciling the noticeable differences observed between the individual cation projections and the overall polar distribution (Figure4g-i). This unique spatial distribution of anion shifts, reminiscent of the mechanism previously observed only in thin films[41] and hybrid materials[64], provides direct evidence and a quantitative measure of the significant role of anion displacements in the bulk in-FiE order of 4LMN. This insight challenges the purely cation-centric view of displacive ferroelectricity and opens a new discussion on the interplay and potential dominance of cation versus anion displacements in governing polar order in bulk oxide materials.

Furthermore, the statistically significant volume of the RMC supercell enabled a rigorous, large-ensemble assessment of local structural distortions. Capitalizing on this coordination bank, we adopted two quantitative descriptors to evaluate the $BO_6$ octahedral distortions in perovskites, inspired by well-established crystallographic approaches[65].

One is bond-length distortion ($\alpha$): Defined as $\alpha = \sigma(L)/\mu(L)$, where $\sigma(L)$ and $\mu(L)$ represent the standard deviation and the mean of B-O bond lengths within a given $BO_6$ octahedron, respectively. A lower $\alpha$ value signifies a more uniform bond-length distribution, with $\alpha = 0$ denoting a perfectly symmetric, undeformed octahedron in terms of bond distances.

The other is bond-angle distortion ($\gamma$): Defined as $\gamma = (1/n)\sum(\theta_i - \theta_{\text{ideal}})^2$, where $n$ is the total number of internal octahedral angles, $\theta_i$ is the actual O-B-O bond angle, and $\theta_{\text{ideal}}$ is the ideal cubic coordinates (90° or 180°). A higher $\gamma$ value denotes greater angular shear or tilting from the ideal perovskite geometry.

The calculated statistical distributions of $\alpha$ and $\gamma$ for all B-site octahedra within the 4LMN supercell are compiled in Supplementary Figure 27. We highlight that applying these quantitative parameters to our large-scale RMC models serves as a powerful statistical metric for mapping local octahedral anomalies and establishing precise structure-property relationships in complex functional perovskites.

## Electrical microstructure

To unravel the electrical microstructural origins underpinning the superior energy storage performance of 100$x$LMN, we conducted a comprehensive analysis of the materials’ impedance spectra (Figure 6 and Supplementary Figure 28).

The frequency-dependent spectra of the inverse imaginary impedance (-*Z”*) and the imaginary part of the electric modulus (*M”*) provide initial insights (Figure 6a, b). The increasing magnitude of the -*Z”* peak with higher $x$ indicates a substantial enhancement in the overall resistivity of the material. Concurrently, the increasing magnitude of the *M”* peak suggests that the characteristic thickness of the dominant resistive regions within the material also grows. While indicative of improved insulating properties, these parameters alone do not fully explain the enhanced energy storage performance. A more crucial observation is the convergence of the characteristic peak frequencies in the $-Z''$ and $M''$ spectra for intermediate compositions (e.g., 4LMN). This convergence signifies a more homogeneous electrical microstructure, reducing the disparity between bulk and grain boundary responses. This trend towards homogenization aligns perfectly with the optimum energy storage performance observed at $x \approx 0.04$.

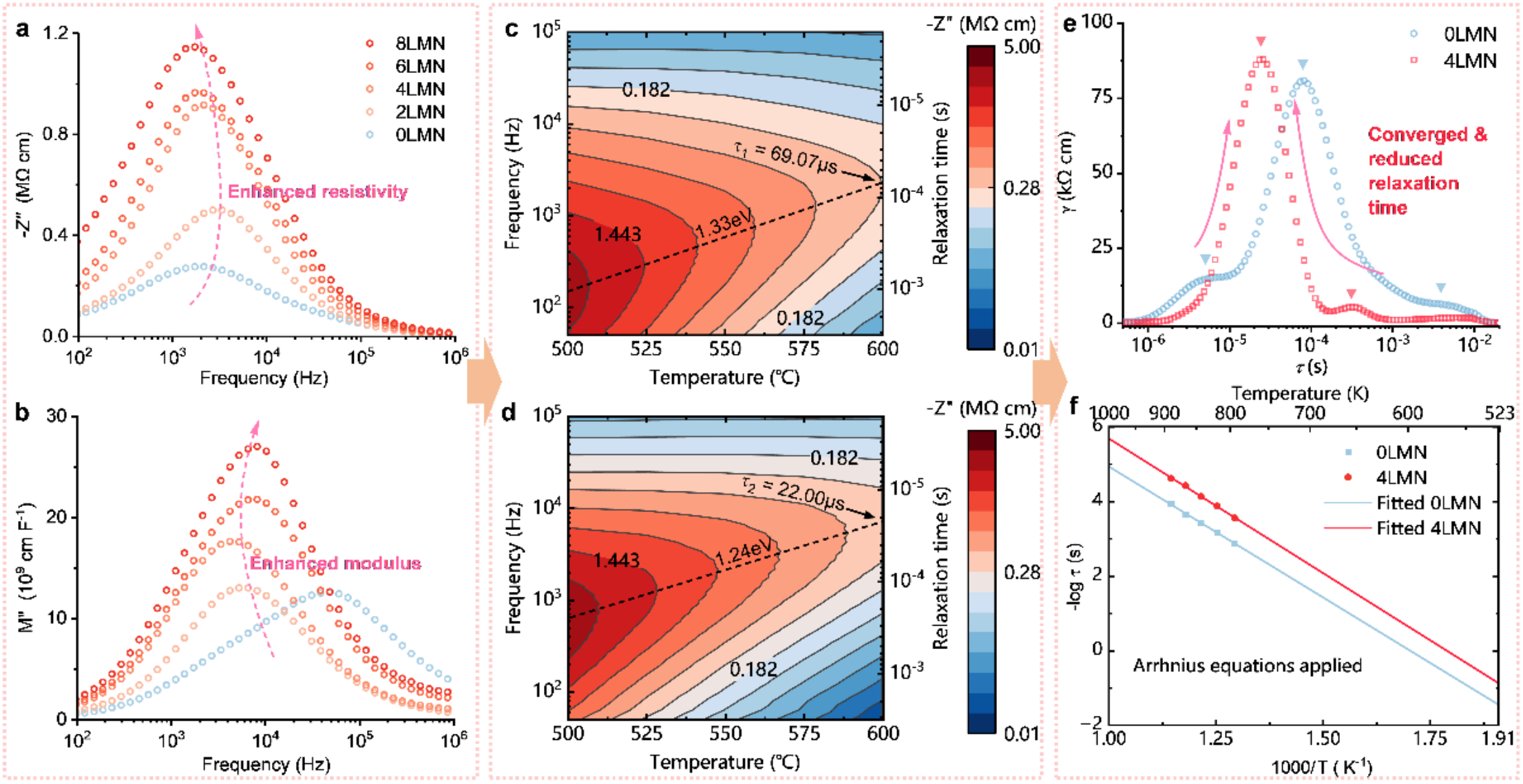

**Figure 6.** Electrical microstructure analysis for 100$x$LMN. (a) Evolution of the inverse imaginary part of impedance ($-Z''$) in the frequency spectrum with increasing $x$ at 600 ℃. (b) Evolution of the imaginary part of electrical modulus ($M''$) response in the frequency spectrum with increasing $x$ at 600 ℃. (c) $-Z''$ of 0LMN in the frequency-temperature space. (d) $-Z''$ of 4LMN in the frequency-temperature space. Insets in C and D are the activation energy ($E_a$) and relaxation time ($\tau$) of the dominating electrical component in 0LMN and 4LMN, respectively. (e) The distribution of relaxation time (DRT) analysis result for 0LMN and 4LMN. (f) Prediction of relaxation time across a wide temperature span.

Further insight is gleaned from the contour plots of $-Z''$ across frequency and temperature (Figure 6c, d). The linear evolution of the dominant electrical response (representing a parallel resistive-capacitive R-C, component) is clearly visible as the dashed line indicates. The activation energy ($E_a$) of this process, extracted from Arrhenius plots (Supplementary Figure 29), reflects the energy barrier for charge transport[66]. Critically, the relaxation time ($\tau$) of this dominant R-C component can be directly determined from the peak frequency ($f_{max}$) in the $-Z''$ spectrum using the relation:

$$\tau = R * C = \frac{1}{2\pi f} \tag{1}$$

Comparison reveals that 4LMN exhibits a significantly reduced relaxation time ($\tau$) compared to 0LMN (Figure 6c, d insets).

To deconvolute the impedance response with minimal a priori assumptions, we employed Distribution of Relaxation Times (DRT) analysis[67] (Supplementary Figure 30, 31 and Supplementary Table 1). This equivalent circuit-free numerical method provides a highly accurate fit to the impedance data (Supplementary Figure 31) and resolves the contribution of different processes based on their characteristic time constants[68]. The DRT results (Figure 6e) confirm a single, dominant relaxation peak for both compositions, with the peak for 4LMN being sharper and shifted to a shorter time constant compared to 0LMN. This further validates the finding of a more homogeneous and faster electrical response in the optimized composition.

By extrapolating the temperature dependence of $\tau$ (Figure 6f), we estimate the relaxation time across a wide temperature range. While the absolute value of $\tau$ increases from microseconds at 600 °C to seconds at lower temperatures due to thermally activated processes[44], the ratio of $\tau$ between 4LMN and 0LMN remains constant (~3) across the entire temperature range. Most importantly, the extrapolated relaxation time at lower temperatures is orders of magnitude longer than the actual charge-discharge timescale of the material (~ns, as measured in Figure 7f). The relaxation time here is associated with localized charge carrier movement, distinct from the discharge time of the material under high electric field. This large separation of time scale ensures that energy loss during ultra-fast discharge is minimized, preventing Joule heating and contributing to the high efficiency ($\eta$).

In summary, impedance spectroscopy reveals that the optimized composition (4LMN) achieves a superior electrical microstructure characterized by: (1) higher resistivity, (2) enhanced electrical homogeneity, and (3) reduced relaxation time. These factors collectively create the ideal electrical environment for high-energy-density and high-efficiency capacitive energy storage, providing a clear microstructural rationale for the macroscopic performance and offering guidelines for future material design.

## Device Scale-up and Practical Validation

To validate the practical applicability of our optimized material, we fabricated multi-layer ceramic capacitors (MLCCs) using 4LMN ceramic powders via a precision, pilot-scale manufacturing process (Supplementary Figure 32). The synthesized powder, with a specific surface area of 2.4 $m^2$ $g^{-1}$ (BET) corresponding to a particle size of ~1 μm and containing few ~12 nm pores (Supplementary Figure 33)[69], served as the dielectric. We employ a slot-die casting technique for the continuous liquid-to-solid manufacturing of ceramic green tapes (Supplementary Figure 34), a method recognized for its high potential in reducing $CO_2$ emissions in functional ceramic manufacturing[70]. Following automated electrode screen printing and tape stacking, the device was co-fired, enabling simultaneous densification of the ceramic and internal electrodes, another sustainable manufacturing step for our prototype (Supplementary Figure 35, 36). This approach demonstrates a viable paradigm for the sustainable manufacturing of advanced functional ceramic components.

Cross-sectional imaging confirms the dense microstructure of the MLCC, with well-defined interdigital electrodes and dielectric layers (Figure 7a and Supplementary Figure 37). The device exhibits exceptional energy storage performance: $W_{rec}$ of 28.2 J $cm^{-3}$ and $\eta$ of 97.1% at 1600 kV $cm^{-1}$ (Figure 7b). Analysis of the field-dependent performance for 4LMN reveals that $W_{rec}$ increases quadratically below ~600 kV $cm^{-1}$ before transitioning to a near-linear regime up to 1600 kV $cm^{-1}$ (Figure 7c), while $\eta$ remains exceptionally high, exceeding 97% across the entire measured field range (100-1600 kV $cm^{-1}$). Benchmarking against state-of-the-art energy storage MLCCs highlights the superior overall performance of our device (Figure 7d). Furthermore, the MLCC demonstrates remarkable operational stability, with variations in both $W_{rec}$ and $\eta$ within 3% over millions of charge-discharge cycles (Figure 7e). The device-to-device reproducibility of the fabricated MLCCs was evaluated via Weibull distribution analysis of Eb (Supplementary Figure 38). The substantially enhanced breakdown field in MLCCs compared to bulk ceramics originates from both geometrical scaling and intrinsic material optimizations. Geometrically, reducing the dielectric layer thickness to 16 μm significantly lowers the defect probability following the classical size-effect scaling law ($E_b \propto d^{-a}$). Intrinsically, the chemical homogeneity, elevated electrical resistivity, and reduced relaxation time in 4LMN effectively suppress localized conduction currents and dielectric heating, enabling the ceramic matrix to sustain extreme electric fields without catastrophic breakdown.

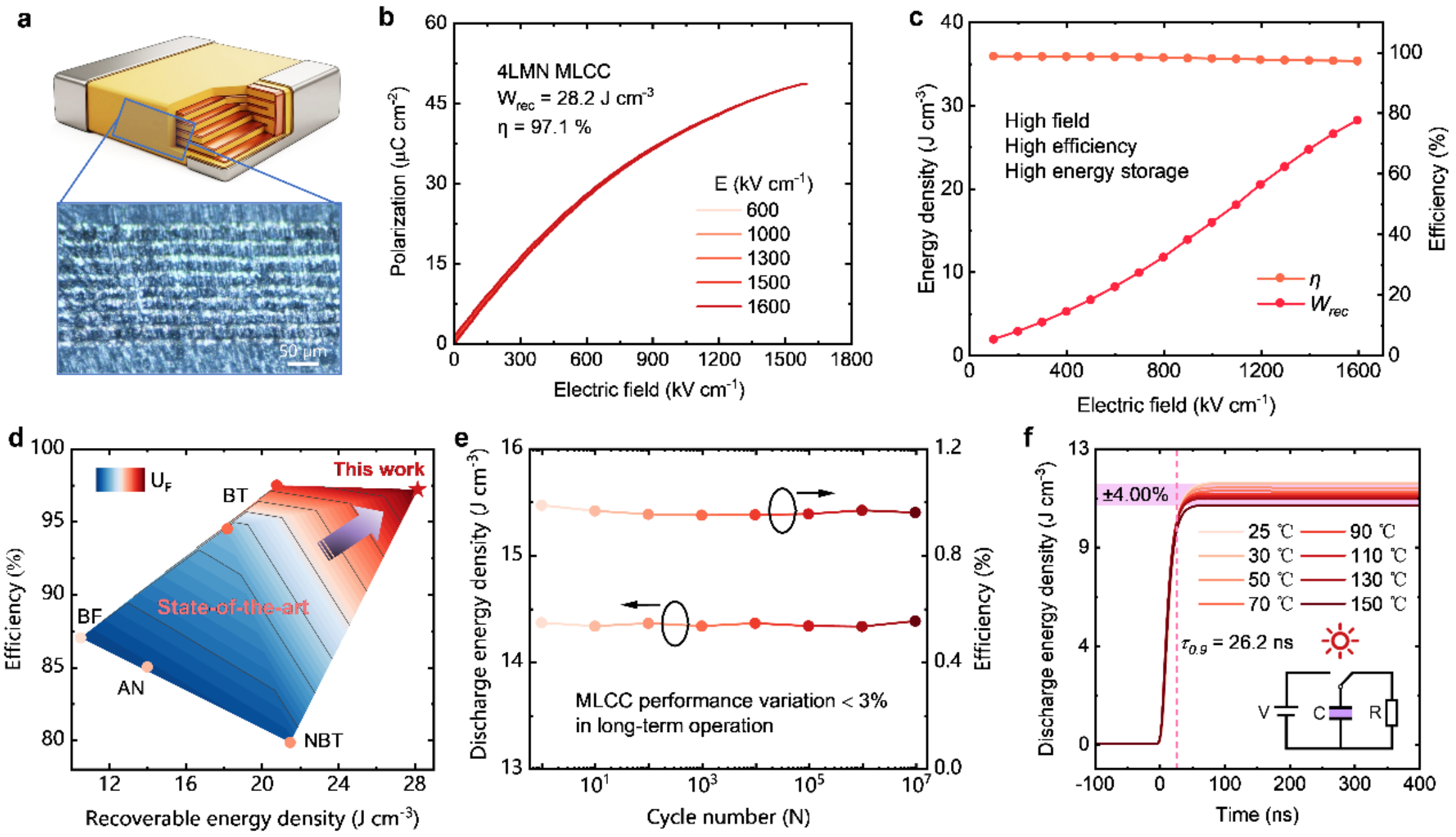

**Figure 7.** MLCC performance and validation. (a) Schematic and corresponding cross-sectional optical micrograph of the fabricated 4LMN-based multilayer ceramic capacitor (MLCC). (The schematic artwork in a was generated using Gemini 3 and edited by the authors.) (b) P-E hysteresis loops of the 4LMN MLCC at various electric fields. (c) Field dependence of $W_{rec}$ and $\eta$ for the 4LMN MLCC. (d) Comparison of $W_{rec}$, $\eta$ and figure-of-merit ($U_F$) for our MLCC with current state-of-the-art energy storage MLCCs[6, 10, 71-73]. (e) Cycle stability of 4LMN MLCC over extended working cycles. (f) Temperature-dependent stability of the discharged energy density ($W_{dis}$) for the 4LMN MLCC within an R-C discharge circuit, demonstrating practical operational robustness.

The practical discharge performance underscores the application readiness and thermal robustness of the material. The energy discharge speed under high electric fields is quantified by the pulsed discharge time ($t_{0.9}$), defined as the time required to release 90% of the maximum discharged energy density ($W_{dis}$). The MLCC, subjected to a 200 Ω load, maintains ultrafast discharge kinetics ($t_{0.9}$ = 26 ns) across varying electric fields (below 800 kV $cm^{-1}$) and temperatures, delivering a power density ($P_{dis}$) of 19 MW $cm^{-3}$ (Figure 7f and Supplementary Figure 39, 40). Both the $W_{dis}$ and $P_{dis}$ shows outstanding thermal stability, with minimal fluctuations within ±4% over the temperature range of 25°C to 150°C (Figure 7f). Under high-field pulsed discharge testing, the 4LMN MLCC exhibits reliable, thermally stable energy release up to 150 °C. At temperatures exceeding 150 °C, thermally activated defect conduction and increased dielectric loss lower the high-field dielectric breakdown strength, setting 150 °C as the current experimental limit for high-field operations. The combination of high energy density, ultrafast power delivery, and reliable thermal performance positions this technology as exceptionally suitable for demanding applications such as electric vehicle power electronics and devices operating in extreme environments.

Nevertheless, to translate these impressive prototype achievements into large-scale industrial deployment, several practical and economic bottlenecks inherent to $NaNbO_3$-based dielectrics need to be considered to compete with commercial $BaTiO_3$ capacitors in mainstream markets. First, industrial-grade $Nb_2O_5$ is substantially costlier than $TiO_2$ and $BaCO_3$, presenting a raw material cost barrier for high-volume consumer electronics. Second, unlike commercial $BaTiO_3$ formulations that rely on core-shell structures to achieve broad permittivity plateaus (e.g., X7R/X8R standards), $NaNbO_3$-based ceramics typically require a trade-off between permittivity and thermal stability across operating windows. Third, while tape-casting and co-firing of $NaNbO_3$ MLCCs are demonstrated here at pilot scale, precise atmosphere control is required during high-temperature sintering to prevent alkali volatilization and maintain stoichiometry. Overcoming these challenges will be key to unlocking their targeted applications in high-power and high-energy-density pulsed power electronics.

# Discussion

Returning to the fundamental question posed at the outset - whether a universal design principle exists for high-performance dielectric materials - we draw an analogy to convergent evolution in biology. Despite diverse chemical bases (e.g., BF, BMT, BT, PT, PZT), optimized energy storage dielectrics consistently converge toward similar atomic-level and macroscopic high electric field characteristics [10, 11, 26, 74-76]. Atomically, this manifests as a more disordered structure with nanoscale regions of varying polarization direction and an overall reduction in polarization magnitude. Macroscopically, it results in a lower permittivity at weak fields but sustained polarization across a broad field range, enabling high energy density.

Prior to this work, these features were discussed qualitatively. Here, we provide a quantitative, straightforward guideline, which is exemplified by the broadened, isotropic distribution of polar displacement vectors (Figure 3f-h) - for designing and identifying high-performance dielectrics. We further propose modified B-O hybridization states, revealed by XAS, as an electronic-level indicator of enhanced performance, though its generality across material systems warrants future investigation. These insights into the electronic structure of 3d/4d transition-metal-based perovskite systems are critical in developing functional materials for future technologies.

# Conclusion

In conclusion, we have developed a new ferroelectric material featuring a unique incommensurate anti-parallel projected nanocolumn-like domain structure, which enables an anion-displacement type polarization mechanism and yields exceptional energy storage performance, with an ultrahigh $W_{rec}$ of 28.2 J $cm^{-3}$ and high $\eta$ of 97.1%. Through comprehensive scanning transmission electron microscopy, synchrotron X-ray scattering, and neutron pair distribution function analysis, we elucidated the atomic-scale origin of this performance by applying two quantitative structural descriptors - bond-length distortion ($\alpha$) and bond-angle distortion ($\gamma$) - to large-ensemble structural models to quantify local octahedral distortion. Furthermore, impedance spectroscopy revealed an optimized electrical microstructure with high resistivity, enhanced homogeneity, and reduced relaxation time, critical for dielectric energy storage. This work establishes a multiscale design strategy spanning sub-atomic anion displacements to mesoscale domain engineering, providing a foundational framework for developing next-generation high-performance dielectric materials.

## Supporting Information

Additional experimental details, materials and methods, including sample preparation (ceramics and MLCCs); structural characterizations (synchrotron and neutron experiments); electrical characterizations, data analysis (performance evaluation, tolerance factor calculation, molar configuration entropy calculation, Weibull distribution, activation energy calculation, XANES data processing, DRT analysis method, MLCC volume calculation) and photographs of experimental setup

## Notes

The authors declare no conflict of interest.

## Acknowledgement

This work was supported by Shenzhen Science and Technology Program (JCYJ20240813162024031), the Hong Kong Polytechnic University (N-ZGWF), and the National Natural Science Foundation of China (No.52472250). We acknowledge the European Synchrotron Radiation Facility (ESRF) for provision of synchrotron radiation facilities and the staff at beamline ID22 for facilitating the measurements. We thank the staff members of the Multi Physics Instrument (https://cstr.cn/31113.02.CSNS.MPI) at the China Spallation Neutron Source (CSNS) (https://cstr.cn/31113.02.CSNS), for providing technical support and assistance in neutron data collection and analysis. We thank National Synchrotron Radiation Laboratory (NSRL) beamlines MCD-A and MCD-B (Soochow Beamline for Energy Materials) at Hefei Light Source for beamtime. We thank the beamline BL01C at the National Synchrotron Radiation Center, Hsinchu, Taiwan for beamtime. Gemini 3 was utilized in the manuscript revision to assist in drafting the schematic graphics and language polishing. The final illustrations were edited, verified, and finalized by the authors.

# ToC Figure

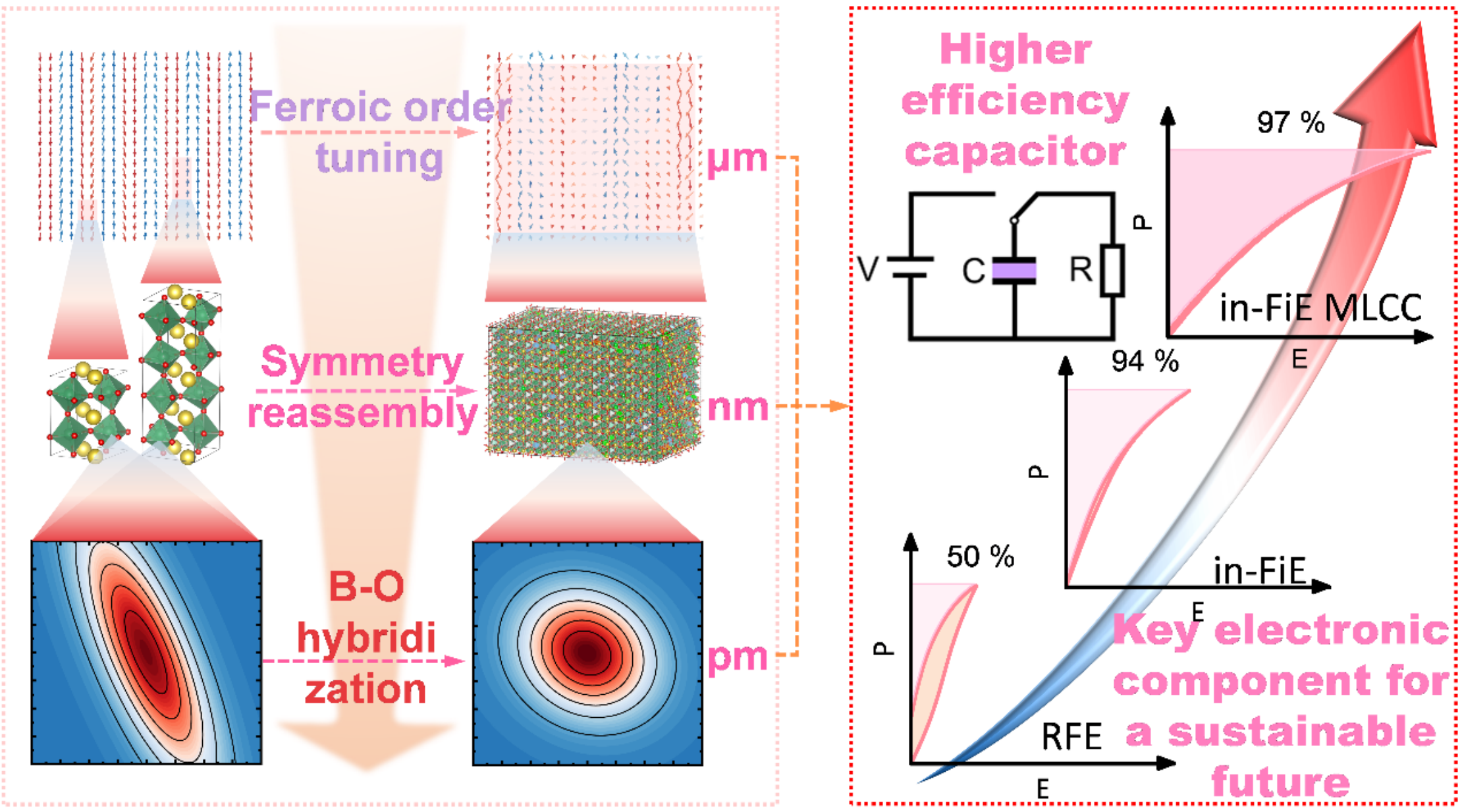

Ferroic order tuning
Symmetry reassembly
B-O hybridi zation
μm
nm
pm
Higher efficiency capacitor
V
C
R
97 %
P
E
in-FiE MLCC
94 %
P
E
in-FiE
50 %
P
E
RFE
Key electronic component for a sustainable future